\documentclass[pdflatex,sn-mathphys-num]{sn-jnl}

\usepackage[T1]{fontenc}%
\usepackage{graphicx}%
\usepackage{multirow}%
\usepackage{amsmath,amssymb,amsfonts}%
\usepackage{amsthm}%
\usepackage{mathrsfs}%
\usepackage[title]{appendix}%
\usepackage[dvipsnames]{xcolor}%
\usepackage{textcomp}%
\usepackage{manyfoot}%
\usepackage{booktabs}%
\usepackage{algorithm}%
\usepackage{algorithmicx}%
\usepackage{algpseudocode}%
\usepackage{listings}%
\usepackage[above,below]{placeins} 
\usepackage{flafter} 
  {\end{threeparttable}\end{center}\csname endtable\endcsname}

\definecolor{opsCodeKeyword}{RGB}{0,0,180}
\definecolor{opsCodeComment}{RGB}{0,140,0}
\definecolor{opsCodeString}{RGB}{160,70,0}
\definecolor{opsCodeRule}{RGB}{145,145,145}
\definecolor{opsCodeBg}{RGB}{250,250,250}

\lstdefinestyle{opside}{
  language=C++,
  basicstyle=\scriptsize\ttfamily,
  keywordstyle=\color{opsCodeKeyword}\bfseries,
  commentstyle=\color{opsCodeComment},
  stringstyle=\color{opsCodeString},
  backgroundcolor=\color{opsCodeBg},
  frame=tb,
  rulecolor=\color{opsCodeRule},
  framerule=0.4pt,
  xleftmargin=0.4em,
  xrightmargin=0.4em,
  aboveskip=0.25em,
  belowskip=0.25em,
  columns=fullflexible,
  keepspaces=true,
  showstringspaces=false,
  breaklines=true,
  tabsize=2,
  morekeywords={
    ops_init,ops_exit,ops_partition,ops_decl_block,ops_decl_dat,
    ops_decl_stencil,ops_par_loop,ops_arg_dat,ops_arg_gbl,
    ops_block,ops_dat,ops_stencil,OPS_READ,OPS_WRITE,
    OPS_ACC0,OPS_ACC1,dim3
  }
}


\begin{document}

\title[Why Autotuning Matters: Exploring GPU Thread Block Sizes and MPI Domain Decomposition for Stencil Applications Using OPS]{Why Autotuning Matters: Exploring GPU Thread Block Sizes and MPI Domain Decomposition for Stencil Applications Using OPS}

\author*[1]{\fnm{Kevin Antonio} \sur{Nava Garcia}}\email{nava.garcia.kevin.antonio@itk.ppke.hu}

\author[1]{\fnm{Istvan Zoltan} \sur{Reguly}}\email{reguly.istvan@itk.ppke.hu}

\affil[1]{\orgdiv{Faculty of Information Technology and Bionics}, \orgname{P\'azm\'any P\'eter Catholic University}, \orgaddress{\city{Budapest}, \country{Hungary}}}

\abstract{Large-scale structured-mesh stencil applications can run for hours or days on
HPC GPU platforms, making launch-configuration choices important. OPS
enables high-level stencil codes to target multiple GPU architectures, but its
GPU backends rely on a default or user-selected global block/workgroup shape.

This paper presents a per-kernel block/workgroup-shape autotuning extension
for OPS that covers single-GPU and multi-GPU runs.
On a single GPU, we evaluate eight applications with 459 kernels across
3 NVIDIA and 2 AMD GPUs. Replaying the best block shape of each kernel improves
923 of 995 application/input/GPU cases over the default OPS shape, with median
speedups of 1.02$\times$--1.18$\times$ per GPU. At a fixed cell count, the
input shape alone changes runtime by a median of 4.7\% and up to 47.2\%. This
motivates analyzing the MPI decomposition, which is fixed at launch and sets
the local sub-domain shape.

We evaluate CloverLeaf3D, SENGA2, and OpenSBLI
TGV StoreNone on 20 nodes of LUMI (160 AMD MI250X GCDs), and TGV StoreNone on 2
to 40 nodes (16 to 320 GCDs), covering 55 application--decomposition cases and
42 distinct decompositions. With tuned block shapes, the fastest alternative
decomposition is 7--10\% faster than the default on 20 nodes and 3--13\%
faster across node counts. Combined with block-shape tuning, the best
decomposition is 1.21$\times$ (SENGA2), 1.37$\times$ (CloverLeaf3D), and
1.49$\times$ (TGV StoreNone) faster than the default OPS run. Finally,
halo-exchange measurements give insight into how each decomposition trades intra-node
against inter-node communication.
}

  \keywords{GPU autotuning, block shape, MPI domain decomposition, multi-GPU systems, OPS DSL,
  structured-mesh stencil applications, performance portability}

\maketitle

\section{Introduction}
  Structured-mesh stencil algorithms are widely used in scientific and engineering simulations, including computational fluid dynamics (CFD), heat transfer, shallow-water
  models, wave propagation, and image processing. These applications typically apply stencil-based computations over structured domains for many time steps. In this context, a kernel is the computation applied at each mesh point, for example
  one stencil update over all grid points. Since such kernels are executed many times in long-running simulations, even modest improvements to individual kernel executions can translate into substantial reductions in total
  application runtime.

  The regular structure of these applications makes them well suited to implementation in a domain-specific programming framework, such as OPS (Oxford Parallel Library for Structured Mesh Solvers): it is designed specifically for applications operating on multi-block structured grids
  and using explicit solvers~\cite{ops-paper}. Rather than requiring developers to write backend-specific GPU or CPU code, OPS lets them describe stencil kernels at a high level. The OPS translator and runtime then generate
  backend-specific implementations for CPUs, GPUs, and distributed-memory systems. This separation improves programmer productivity and performance portability: developers focus on the numerical method, while
  OPS manages backend code generation, data movement, halo exchanges, and kernel launches.

However, portability does not imply performance portability. Even when the same OPS application can run across different
  GPU architectures, the performance of the generated code still depends on low-level execution parameters. Prior work has shown that
  GPU heterogeneity makes a single tuning choice unlikely to be optimal across devices and kernels, and has identified workgroup
  configuration as one possible direction for performance improvement~\cite{petrovic2020ktt}. This paper addresses this with a per-kernel
  block/workgroup-shape autotuning extension for OPS, evaluated first on single GPUs; we write \emph{block shape} for short. A key finding there is that, at a fixed cell count,
  changing only the input shape changes the wall-clock time: some shapes are slower and others are faster. This
  motivates the analysis of the MPI decomposition. Beyond the kernel and block shape, the
  halo exchange~\cite{ops_api_halo_exchange}, which copies the faces of each sub-domain to the neighboring processes, becomes more significant in the multi-GPU context because of the MPI
  communication~\cite{ops_dev_mpi_support} within and across nodes, whose cost depends on the local sub-domain geometry.
  Together, these effects motivate
  tuning both the block shape and the MPI decomposition, since different configurations may be favored. OPS currently uses a default
  block shape and a default MPI decomposition, which can limit performance. This creates an opportunity for automatic block-shape
  selection in the OPS runtime and for MPI decomposition selection before runtime.
  This article is an extended version of our conference paper~\cite{nava2026hpec}. The tuning mechanism
  (Section~\ref{sec:autotuning}), its single-GPU evaluation (Sections~\ref{sec:overview}--\ref{sec:input-shape}),
  and the related work are taken from it with editorial changes. The new material is the multi-GPU study of the
  MPI decomposition: the halo-exchange instrumentation (Section~\ref{sec:halo-instrumentation}), the speedups
  $S_{\mathrm{MPI}}$ and $S_{\mathrm{total}}$, and the results on 2 to 40 nodes (Section~\ref{sec:mpi-results}).

 \subsection{Why This Remains Unsolved}

Choosing an GPU thread block shape is deceptively simple. Many shapes
  are logically valid, but GPU threads execute in fixed-size groups, such as
  NVIDIA warps of 32 threads and AMD wavefronts of 64 threads~\cite{gpu_vendor_guides}.
  Poorly chosen shapes can leave lanes idle or restrict resident parallel work.
  They also affect occupancy: larger blocks may reduce the number of concurrent
  blocks per unit, while blocks that are too small may expose too little work.
  Maximum occupancy, however, does not guarantee best performance~\cite{Volkov2010Better}.

 The best block shape is not universal. It depends
  on the kernel, the iteration-space geometry, the stencil access
  pattern, and the target GPU architecture. A shape that performs
  well for one kernel may be suboptimal for another kernel in the
  same application, or for the same kernel on a different GPU.
  This is particularly relevant for structured-mesh applications,
  where many different kernels may operate over different
  ranges, dimensions, and data access patterns. Zhang and
  Mueller~\cite{zhang2013stencilautotuning} made a related
  observation for generated 3D stencil codes, showing that the
  best block-related configuration depends on the stencil pattern
  and GPU architecture.

  Manual tuning does not scale to a production application setting. A single global block
  shape cannot capture per-kernel differences, yet repeated profiling distracts
  application developers from numerical correctness and model development. OPS is
  a natural place to automate this choice because it separates user-written
  stencil kernels from backend-specific generated code. This paper integrates per-kernel
  block-shape selection inside the OPS runtime and generated GPU
  wrappers, enabling tuning without changes to application code.

  This leads to the multi-GPU case. There, the domain is split across
  GPUs by an MPI decomposition that is fixed at launch and cannot change during
  execution. The decomposition determines the halo-exchange cost between
  sub-domains, both intra-node and inter-node, and the local sub-domain shape on which each kernel's thread block
  shape is tuned. OPS applies a default decomposition, and it is not known
  how much performance a better one can recover, or how it interacts with the
  tuned block shapes. We hypothesize that, at a
  fixed global problem size and fixed resources, performance improvements from a tuned MPI
  decomposition and per-kernel block-shape
  tuning compound, achieving significantly lower wall-clock times than either optimization alone.

\subsection{Contributions}

In this paper, we make the following contributions:
\begin{itemize}

\item A transparent per-kernel block-shape autotuning mechanism integrated into the OPS runtime and generated GPU backend wrappers.

\item A replay mode that applies selected per-kernel shapes from a prior tuning run, isolating their performance effect from online search overhead.

\item A single-GPU evaluation across eight structured-mesh applications, 459  kernels, and 3 NVIDIA and 2 AMD GPUs, including speedup distributions, representative wall times, and input shape sensitivity.

\item A multi-GPU evaluation on LUMI covering 55 application--decomposition
cases on 2 to 40 nodes, showing the additional speedup obtained beyond the tuned
block shape alone.

\item An analysis of the MPI decompositions across different applications, derived from the evaluated data.
\end{itemize}

\section{Related Work}

Autotuning is a well-established strategy for recovering performance portability by empirically
selecting implementation or execution parameters for a platform. ATLAS~\cite{whaley2001atlas}
demonstrated this idea for dense linear algebra routines in BLAS, while OSKI~\cite{vuduc2005oski}
applied automatic tuning to sparse matrix kernels such as sparse matrix-vector multiply and sparse
triangular solve. In the GPU context, Tillmann et al.~\cite{tillmann2014} proposed AtuneRT, an
online autotuner using Nelder--Mead to search CUDA launch parameters. Their method tunes scalar
block size, expressed as total threads per block, and loop unrolling, reporting up to 33\% speedup
over hand-picked defaults. However, scalar block-size tuning does not capture per-dimension
block shape $(b_x,b_y,b_z)$, which matters for structured meshes because equal thread
counts can interact differently with geometry, stencil access, and memory layout.
Kokkos~\cite{kokkos2014} is a C++ performance-portability library that targets multiple HPC backends
from a single source program. Its autotuning subsystem exposes a callback protocol that delegates
performance-sensitive parameters, such as tile dimensions, block/workgroup sizes, and algorithmic
variants, to an external plugin loaded at runtime. Implementations such as APEX~\cite{huck2015apex},
built on Active Harmony~\cite{tiwari2009activeharmony}, and Tasmanian illustrate the range of search
strategies this interface supports~\cite{kokkostuningdesign}. Kokkos requires users to adopt its
programming model and integrate tuning callbacks; it does not generate kernel code on the user's
behalf, so launch-parameter optimization remains an application-level concern. In contrast, OPS
separates high-level user code from generated low-level implementation details, making automatic
block-shape selection possible below the user's level of abstraction. Kernel Tuning
Toolkit (KTT)~\cite{petrovic2020ktt} autotunes CUDA and OpenCL kernels by exploring
programmer-defined parameters, such as workgroup size, tiling, memory placement, thread coarsening,
and loop unrolling. These parameters must be exposed through KTT, which manages kernel compilation,
execution, and measurement. Zhang and Mueller~\cite{zhang2013stencilautotuning} present a framework that generates
and autotunes 3D stencil codes for GPU clusters from compact stencil specifications. Their
exhaustive search considers logical block sizes, CUDA thread-block dimensions, and texture-memory
usage to select the best valid configuration for each stencil and GPU. Their work targets generated
CUDA stencil implementations, whereas ours tunes OPS-generated kernels across complete applications
and multiple GPU backends. Kernel Tuner~\cite{werkhoven2019kerneltuner} is a Python framework for
autotuning CUDA, OpenCL, and C kernels over user-exposed parameters such as block dimensions,
tiling, and unrolling. Both KTT and Kernel Tuner require the programmer to expose the tuning parameters. In contrast, our work tunes block shapes inside the OPS runtime and generated GPU backend, without external scripts and without parameterizing, rewriting, or annotating user-written kernels, and records the selected per-kernel shapes for replay. Cui and Feng~\cite{cui2021iterml} proposed IterML, an iterative
machine-learning framework for pruning the parameter search space and tuning GPU thread-block
dimensions. This approach aligns with our future work on intelligent parameter tuning, although the
framework and benchmarks differ.

\section{Background}

\subsection{OPS Workflow}

\begin{figure}[!ht]
        \centering
        \includegraphics[width=0.48\textwidth]{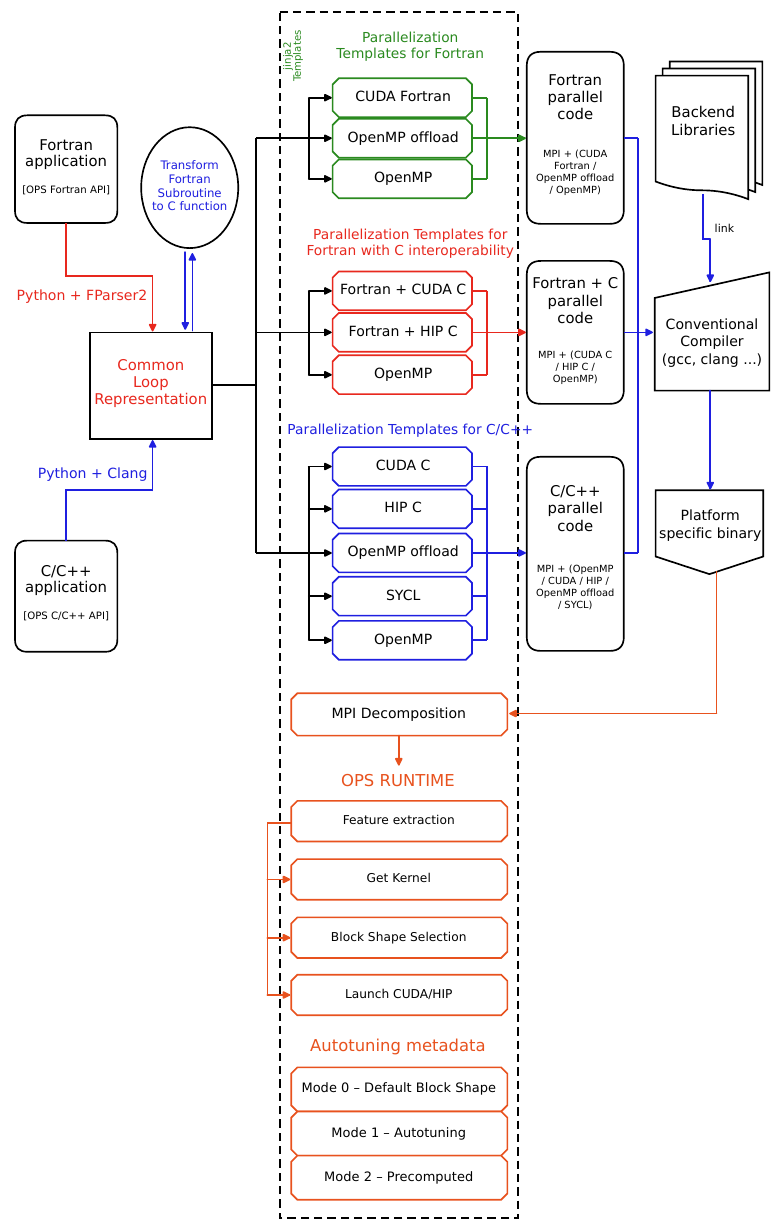}
        \caption{OPS source-to-backend workflow with runtime block-shape tuning.}
        \label{fig:ops-workflow-tuning}
  \end{figure}

Figure~\ref{fig:ops-workflow-tuning} summarizes the overall OPS workflow used in
  this work, from the high-level application description to backend generation, MPI decomposition and runtime block-shape selection, and autotuning metadata management.

Autotuning is the process in which, at runtime, OPS tries different block shapes for each kernel on its local iteration range (Section~\ref{sec:autotuning}). The goal is to find the best block shape for each kernel and save it, so that the application can then be re-executed with the best block shape of every kernel.

 \subsection{OPS: Kernel and Launch Metadata}

 Parallel execution is expressed
  through \texttt{ops\_par\_loop}, which applies a user-written single-point
  kernel over an iteration range and binds it to datasets, stencils, and access
  modes.

  Listing~\ref{lst:ops-user-kernel} shows a simplified OPS kernel and its
  corresponding parallel-loop invocation. The function \texttt{apply\_stencil}
  defines the point-wise computation, while the \texttt{ops\_par\_loop} call
  describes how that computation is applied over the structured grid.

  \begin{lstlisting}[style=opside,
  caption={Simplified OPS user kernel and parallel-loop invocation.},
  label={lst:ops-user-kernel}]
  void apply_stencil(const ACC<double>& A, ACC<double>& Anew)
  {
    Anew(0,0) = 0.25 * (
        A( 1, 0) + A(-1, 0) +
        A( 0, 1) + A( 0,-1));
  }

  int range[] = {1, nx - 1, 1, ny - 1};

  ops_par_loop(apply_stencil, "apply_stencil", block, 2, range,
    ops_arg_dat(A,    1, S2D_5PT, "double", OPS_READ),
    ops_arg_dat(Anew, 1, S2D_00,  "double", OPS_WRITE));
  \end{lstlisting}

  This call exposes the metadata used by OPS to generate backend code. Here,
  \texttt{A} is read through a 5-point stencil \texttt{S2D\_5PT}, \texttt{Anew} is written at every grid point through
  \texttt{S2D\_00}, and the range defines the grid region. More generally, each
  \texttt{ops\_par\_loop} identifies the kernel, dimensionality, iteration space,
  datasets, stencil descriptors, and access modes.

  The source-to-source translator then generates OpenMP, CUDA, HIP, SYCL, and
  MPI-enabled variants. For GPU backends, the generated host wrapper computes
  the local range, selects a block/workgroup shape (a thread block in CUDA and HIP, a workgroup in SYCL), constructs the launch grid,
  and invokes the device kernel. Listing~\ref{lst:ops-generated-launch} shows
  the launch point relevant to this work. Only the CUDA and HIP backends are
  evaluated in this paper.

  \begin{lstlisting}[style=opside,
  caption={Generated GPU launch path where the block shape is selected before launching the generated kernel.},
  label={lst:ops-generated-launch}]
  dim3 block = ops_get_kernel_block_size(
    kernel_id, dim, local_range, nargs, args,
    maxThreadsPerBlock, numRegs);

  dim3 grid((range_x - 1) / block.x + 1,
            (range_y - 1) / block.y + 1);

  ops_apply_stencil<<<grid, block>>>(...);
  \end{lstlisting}

  This generated launch path is the integration point considered here: in the
  baseline the selector returns the default shape, and the
  autotuning extension changes only how the block shape is selected at
  this point; it does not modify the OPS data model, user-written kernels, or
  \texttt{ops\_par\_loop} interface.

\subsection{Wall-Clock Time Breakdown}

\begin{figure}[!ht]
  \centering
  \includegraphics[width=\textwidth]{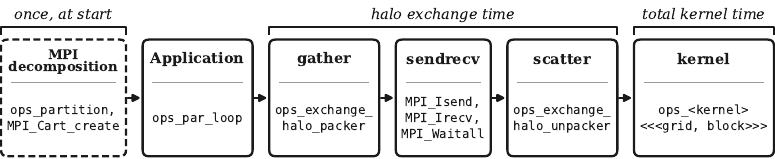}
  \caption{Steps of an OPS run: the MPI decomposition and, for every parallel loop, the halo exchange (gather, sendrecv and scatter) followed by the kernel.}
  \label{fig:halo-exchange}
\end{figure}

Figure~\ref{fig:halo-exchange} shows the steps of an OPS run and how the wall-clock time of a parallel loop is divided into halo exchange time and kernel time.

Before any loop runs, OPS partitions the domain among the MPI processes (\emph{MPI decomposition}), which fixes the neighbors of each process. Then, when the application asks OPS to run a loop that needs the borders of the neighboring processes, OPS first packs the data into a buffer (\emph{gather}) and calls \texttt{MPI\_Isend} and \texttt{MPI\_Irecv}. The MPI library then moves the data through the network, or through memory when the neighbor is on the same node (\emph{sendrecv}). When the data arrives, OPS unpacks it into the halo region (\emph{scatter}) and runs the kernel.

\FloatBarrier

  \subsection{OPS: MPI Decomposition}

  OPS uses the blocks, datasets, and stencils declared by the application to manage the halo regions and the MPI domain decomposition~\cite{ops-paper}.

  Listing~\ref{lst:ops-partition} shows how an application triggers the MPI
  domain decomposition. After declaring the block and its datasets, the
  application calls \texttt{ops\_partition} once, before the first parallel
  loop. The application does not specify how the domain is split: OPS obtains the number of processes along each dimension from \texttt{MPI\_Dims\_create}.

  \begin{lstlisting}[style=opside,
  morekeywords={ops_init, ops_block, ops_dat, ops_decl_block, ops_decl_dat, ops_partition, ops_par_loop},
  caption={Simplified OPS application setup and call to the MPI domain decomposition.},
  label={lst:ops-partition}]
  ops_init(argc, argv, 1);

  ops_block block = ops_decl_block(3, "grid");

  int size[] = {nx, ny, nz};
  ops_dat A = ops_decl_dat(block, 1, size, base, d_m, d_p,
                           (double*)NULL, "double", "A");

  ops_partition("");

  \end{lstlisting}

  \subsection{Applications}

For block-shape autotuning, we evaluate 2D and 3D OPS applications from structured-mesh domains, including
  CloverLeaf in 2D and 3D (CL2D, CL3D), a compressible hydrodynamics proxy application ported to OPS~\cite{mudalige2014cloverleaf}, and SENGA2, a high-order finite-difference
  turbulent reacting-flow solver re-engineered with OPS~\cite{cant2012senga2}.
  The suite also covers the OpenSBLI-based Taylor-Green vortex
  solvers TGV StoreAll (TGV-SA) and TGV StoreNone
  (TGV-SN)~\cite{lusher2021opensbli}, TTI3D for seismic wave propagation, LBM2D,
  a D2Q9 lattice Boltzmann solver, and LAPL2D, a two-dimensional
  Laplace/Poisson stencil solver (all in the OPS repository). These applications span 2D and 3D domains,
  memory-access patterns, computational intensities, stencil patterns, and
  kernel counts from a few kernels to more than one hundred generated parallel loops per application (Table~\ref{tab:app_kernels}).

  This diversity motivates using individual generated kernels, rather than the
  full application, as the unit for block-shape selection.

   \begin{table}[!ht]
    \centering
    \caption{Applications used in the evaluation. All eight are used in the single-GPU experiments; CL3D, SENGA2, and TGV-SN are also used in the multi-GPU experiments.}
    \label{tab:app_kernels}
    \begin{tabular}{@{}lllr@{}}
    \toprule
    \textbf{App} & \textbf{Dim.} & \textbf{Problem / method} & \textbf{Kernels} \\
    \midrule
    CL3D   & 3D & Explicit compressible hydrodynamics & 140 \\
    CL2D   & 2D & Explicit compressible hydrodynamics & 82 \\
    SENGA2 & 3D & Turbulent reacting-flow combustion CFD & 102 \\
    TGV-SA & 3D & Compressible Taylor-Green vortex, derivatives stored & 86 \\
    TGV-SN & 3D & Compressible Taylor-Green vortex, derivatives recomputed & 26 \\
    TTI3D  & 3D & 8th order finite-difference seismic wave propagation & 3 \\
    LBM2D  & 2D & Explicit lattice Boltzmann D2Q9 method & 15 \\
    LAPL2D & 2D & Iterative Laplace/Poisson stencil solver & 5 \\
    \botrule
    \end{tabular}
  \end{table}

\FloatBarrier 
\section{Baseline and Autotuning Design in OPS}
\label{sec:autotuning}

Before each generated GPU kernel launch, OPS calls a selector that maps the
kernel metadata and backend limits to a block shape
$B=(b_x,b_y,b_z)$, with unused dimensions set to one. The selector (Algorithm~\ref{alg:select}) dispatches to the active mode and returns only the block shape; the generated wrapper then
computes the launch grid as $G=\lceil R/B\rceil$ per dimension, where $R=(r_x,r_y,r_z)$ is
the iteration range of the kernel on the local sub-domain, in grid points per
dimension, and launches the kernel once.

The three modes are:
\begin{itemize}
\item \textbf{Mode 0: Default Block Shape.}
The baseline mode uses the standard OPS launch path shown in Listing~\ref{lst:ops-generated-launch}. The default block shape is $(32,4,1)$, corresponding to 128 GPU threads or work-items per launch block.

\item \textbf{Mode 1: Dynamic Autotuning Mode.}
Mode~1 maintains a per-kernel tuning state and tests one valid candidate shape
per kernel invocation until all candidates have been evaluated
(Algorithm~\ref{alg:mode1}).
\item \textbf{Mode 2: Precomputed Replay.}
Mode~2 replays the best block shapes recorded by Mode~1 before each generated
kernel launch. Entries are keyed by kernel identity, backend/GPU,
dimensionality, and normalized local range/input shape, distinguishing the same
kernel across geometries or devices. If no match is found, the runtime falls
back to the default shape; the same selector is used by the CUDA and HIP
wrappers.
\end{itemize}

\begin{algorithm}[!ht]
  \caption{Global OPS Block-Shape Selection}
  \label{alg:select}
  \footnotesize
  \begin{algorithmic}[1]
    \Require kernel id $k$, dimensionality $d$, range $R$, arguments $A$,
    backend limits $L$
    \Ensure Block shape $B$
    \State Read the autotuning mode $m$
    \If{$m = 0$}
      \State $B \gets \Call{DefaultBlock}{k,d,R,A,L}$
    \ElsIf{$m = 1$}
      \State $B \gets \Call{AutotuneBlock}{k,d,R,A,L}$
    \ElsIf{$m = 2$}
      \State $B \gets \Call{PrecomputedBlock}{k,d,R,A,L}$
    \EndIf
    \State \Return $B$
  \end{algorithmic}
\end{algorithm}

   \begin{algorithm}[!ht]
    \caption{Mode 1: Dynamic Autotuning}
    \label{alg:mode1}
    \scriptsize
    \begin{algorithmic}[1]
      \Require kernel id $k$, dimensionality $d$, range $R$, backend limits $L$
      \Ensure Block shape $B$
      \State Get tuning state $\sigma$ and open the run-specific CSV log
      \If{a pending candidate from the previous invocation has elapsed time $t$}
        \State Append $(k,\sigma.pending,t)$ to the CSV log
        \If{$t < \sigma.best\_time$}
          \State Update $\sigma.best \gets \sigma.pending$ and $\sigma.best\_time \gets t$
        \EndIf
        \If{all candidates tested} \State Mark $\sigma$ decided and save $\sigma.best$ \EndIf
      \EndIf
      \If{$\sigma$ is decided} \State \Return $\sigma.best$ \EndIf
      \State Build valid power-of-two set $C$ with $32 \leq b_xb_yb_z \leq \min(1024,L)$
      \State Add the default shape to $C$ if missing
      \State Select the next untested candidate $B \in C$ for this invocation
      \State Store $B$ as $\sigma.pending$ for timing after the wrapper launch
      \State \Return $B$
    \end{algorithmic}
  \end{algorithm}

The MPI decomposition $P=P_x{\times}P_y{\times}P_z$ (Listing~\ref{lst:ops-partition}) sets the local range of each process,
$R \approx (n_x/P_x,\,n_y/P_y,\,n_z/P_z)$, where $N=(n_x,n_y,n_z)$ is the
global grid size, and therefore $G$ and the best $B$. The baseline is the default decomposition given by \texttt{MPI\_Dims\_create}, with the default block shape (Mode~0).

\section{Evaluation Methodology}
\label{sec:methodology}

\begin{figure}[!ht]
    \centering
    \includegraphics[width=0.65\textwidth]{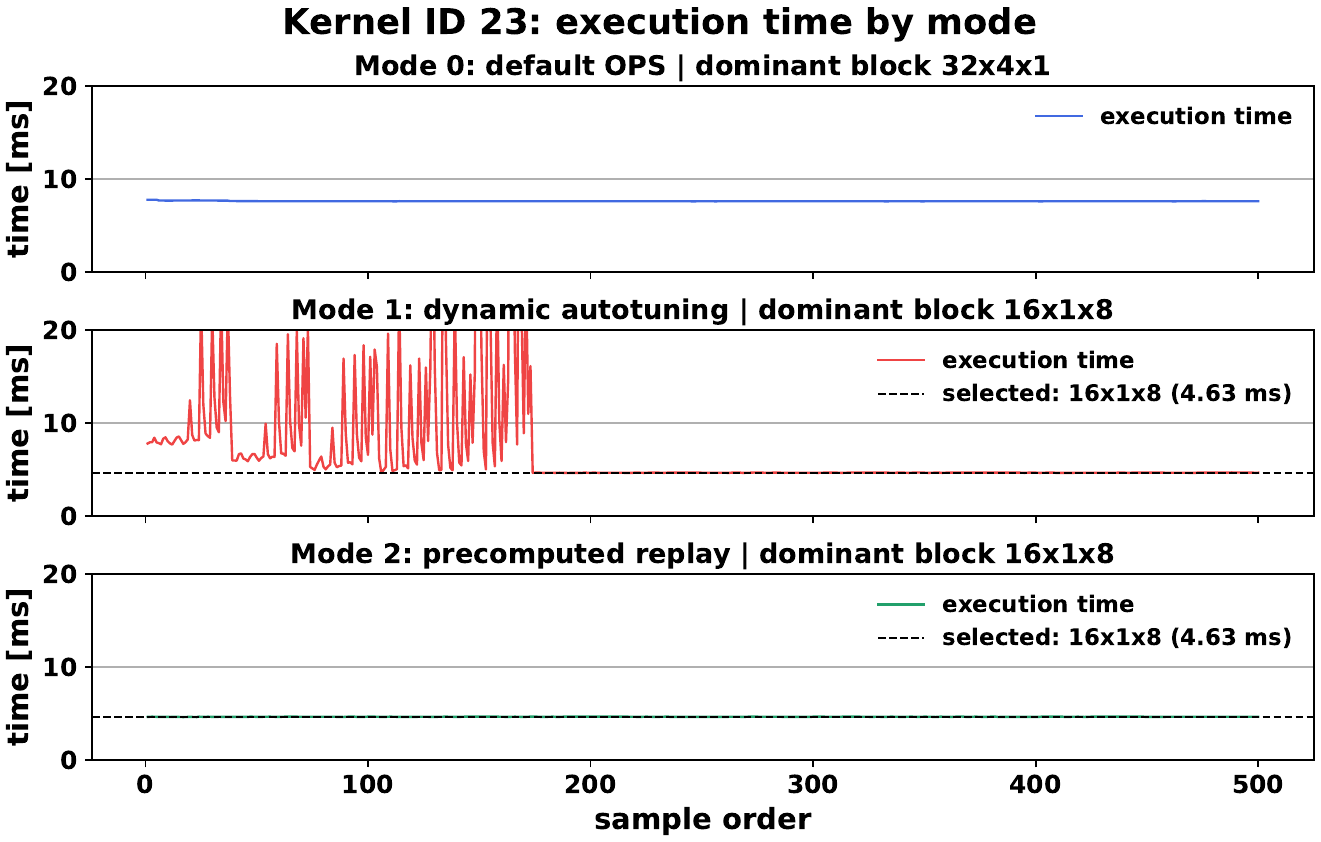}
     \caption{Timing of kernel ID~23 of TGV-SN ($400{\times}300{\times}225$ cells) on A100 in the three OPS selection modes. Mode~1 tests 173 shapes; the axis is cut at 20\,ms (slowest candidate: 74.9\,ms).}
    \label{fig:mode-comparison-tgvstorenone}
  \end{figure}

 OPS exposes default execution, dynamic autotuning, and precomputed replay as
  separate measurement paths, separating online-search overhead from the
  performance of the selected block shapes. Figure~\ref{fig:mode-comparison-tgvstorenone}
  illustrates this for kernel ID~23 on an NVIDIA A100: dynamic autotuning shows
  candidate-shape spikes before reusing the selected shape, while precomputed
  replay skips the search and applies that shape directly. For production-style
  runs with many solver iterations, the one-time Mode~1 exploration cost is
  amortized by reusing the selected shapes, so for our benchmarking, precomputed replay is the representative performance path.

   We report speedup for each application and input configuration as
  \[
  S = \frac{T_{\mathrm{default}}}{T_{\mathrm{precomputed}}},
  \]
  where $T_{\mathrm{default}}$ uses the default OPS block shape and
  $T_{\mathrm{precomputed}}$ replays the best shape selected for each kernel.

  Each configuration fixes the computational domain and solver iteration count.
  In the single-GPU experiments, we execute each configuration five times under
  the same application, input, GPU, and selection mode, and
  report median wall times; each multi-GPU run is executed once.

  For the MPI decomposition study we report two additional speedups for each
  application. Let $P_0$ be the default decomposition and $P$ a candidate
  decomposition. The decomposition speedup isolates the effect of $P$ with the
  block shapes already tuned,
  \[
  S_{\mathrm{MPI}} = \frac{T_{\mathrm{precomputed}}(P_0)}{T_{\mathrm{precomputed}}(P)},
  \]
  and the total speedup compares the untuned baseline with the fully tuned
  configuration,
  \[
  S_{\mathrm{total}} = \frac{T_{\mathrm{default}}(P_0)}{T_{\mathrm{precomputed}}(P)},
  \]
  where $T_{\mathrm{default}}(P_0)$ is the wall-clock time with the default
  block shape and the default decomposition, and
  $T_{\mathrm{precomputed}}(\cdot)$ is the wall-clock time when the best shape
  selected for each kernel is replayed on the given decomposition. The total speedup is the product of the two effects,
  $S_{\mathrm{total}} = S \cdot S_{\mathrm{MPI}}$, with $S$ measured on $P_0$.

\subsection{Halo Exchange Instrumentation}
\label{sec:halo-instrumentation}

For the MPI decomposition study we also measure the halo exchange. We
instrumented the halo exchange of the OPS MPI backend, which belongs to the
runtime stage of the workflow in Figure~\ref{fig:ops-workflow-tuning} and
follows the steps of Figure~\ref{fig:halo-exchange}. Every MPI process
accumulates, for each dimension, the time spent in gather, sendrecv, and
scatter, and the number of bytes it sends. At the end of the run, when the OPS
diagnostic level is above one, each process prints these counters as one line
of its own log, and our run scripts record the node on which each process ran.
All halo times and volumes in Figures~\ref{fig:halo-volume-intra-inter} and~\ref{fig:halo-intra-inter-all} are computed from these lines. In the following, a \emph{rank} is the index of an
MPI process, from $0$ to $n-1$.

The \emph{halo volume} of a run is the data sent per rank, averaged over the
ranks, in GB ($10^9$ bytes): the bytes that each rank sends in the three
directions are read from the log, averaged across ranks.

A halo exchange is \emph{intra-node} when the two ranks run on the same node,
and \emph{inter-node} otherwise. OPS arranges the ranks in a non-periodic
Cartesian grid of $P_x{\times}P_y{\times}P_z$ processes, created without
reordering, so the neighbors of rank $r$ in $x$, $y$, and $z$ are at rank
offsets $\pm P_y P_z$, $\pm P_z$, and $\pm 1$. In our runs the ranks are placed
on the nodes in consecutive groups of $g=8$, which we verified with the node
recorded for every rank, so the node of rank $r$ is $\lfloor r/g \rfloor$.
Algorithm~\ref{alg:neighbour-class} uses these two facts to classify each
direction of a rank: intra-node if all its neighbors in that direction are on
its node, inter-node if none is, and mixed if one neighbor is on its node and
the other is not.

\begin{algorithm}[!ht]
  \caption{Classification of the directions of a rank as intra-node or inter-node}
  \label{alg:neighbour-class}
  \footnotesize
  \begin{algorithmic}[1]
    \Require rank $r$, MPI decomposition $P_x{\times}P_y{\times}P_z$, ranks per node $g$
    \Ensure class of each direction of $r$
    \State $(d_x, d_y, d_z) \gets (P_y P_z,\ P_z,\ 1)$ \Comment{rank offset of a neighbor}
    \For{each direction $a \in \{x, y, z\}$}
      \State $\mathcal{V} \gets$ neighbors of $r$ in $a$: the ranks $r - d_a$ and $r + d_a$, omitting those beyond the boundary of the process grid
      \If{$\mathcal{V}$ is empty}
        \State skip direction $a$
      \ElsIf{every $v \in \mathcal{V}$ has $\lfloor v/g \rfloor = \lfloor r/g \rfloor$}
        \State direction $a$ is \emph{intra-node}
      \ElsIf{no $v \in \mathcal{V}$ has $\lfloor v/g \rfloor = \lfloor r/g \rfloor$}
        \State direction $a$ is \emph{inter-node}
      \Else
        \State direction $a$ is \emph{mixed}
      \EndIf
    \EndFor
  \end{algorithmic}
\end{algorithm}

Algorithm~\ref{alg:intra-inter-split} then splits the halo volume into
intra-node and inter-node traffic. The log has one byte count per direction,
not per neighbor, so the bytes of a mixed direction are divided equally
between the two classes; this is the only estimate in the split.
This division is accurate for the volume, because the two faces that a rank
sends in one direction have nearly the same size. We do not apply it to the
halo time: the two exchanges of a direction are issued together and awaited
with a single \texttt{MPI\_Waitall}, so the time of a mixed direction is
expected to be dominated by the slower inter-node exchange.

\begin{algorithm}[!ht]
  \caption{Split of the halo volume into intra-node and inter-node traffic}
  \label{alg:intra-inter-split}
  \footnotesize
  \begin{algorithmic}[1]
    \Require run log of a run with $n$ MPI ranks, MPI decomposition $P_x{\times}P_y{\times}P_z$, ranks per node $g$
    \Ensure intra-node and inter-node halo volume per rank, $V_{\mathrm{intra}}$ and $V_{\mathrm{inter}}$, in GB
    \State $I \gets 0$, $E \gets 0$ \Comment{totals of intra-node ($I$) and inter-node ($E$) GB}
    \For{each rank $r$}
      \For{each direction $a \in \{x, y, z\}$}
        \State $b \gets$ GB sent by $r$ in direction $a$, from the log
        \State $c \gets$ class of direction $a$ of $r$, given by Algorithm~\ref{alg:neighbour-class}
        \If{$c$ is intra-node}
          \State $I \gets I + b$
        \ElsIf{$c$ is inter-node}
          \State $E \gets E + b$
        \ElsIf{$c$ is mixed}
          \State $I \gets I + b/2$, $E \gets E + b/2$
        \EndIf
      \EndFor
    \EndFor
    \State \Return $V_{\mathrm{intra}} \gets I/n$, $V_{\mathrm{inter}} \gets E/n$
  \end{algorithmic}
\end{algorithm}

\section{Experimental Setup}
\label{sec:setup}

Table~\ref{tab:app_kernels} summarizes the benchmark applications, while
Table~\ref{tab:problem-configs} reports the input configurations and iteration
counts of the single-GPU experiments. All benchmarks are OPS implementations.

The single-GPU experiments were performed on five GPU platforms: NVIDIA V100 16 GB,
NVIDIA A100 40 GB, NVIDIA H100 80 GB, AMD Instinct
MI300A 128 GB nominal HBM, and AMD Instinct MI250X using one of its two graphics
compute dies (GCD, 64 GB), labeled MI250 in the tables and figures. The MI250X
experiments were run on LUMI, while the remaining platforms were evaluated on
separate systems.

Most applications use 30 input configurations: three problem sizes of
approximately 8, 27, and 64 million cells, with ten input shapes per size. SENGA2 uses five 3D input shapes of 16.8 million cells each, from the cubic
$256^3$ to $1024{\times}512{\times}32$, on H100, MI300A, and A100 only;
the SENGA2 cases exceeded V100 memory, and MI250 SENGA2 runs are not included.
LBM2D has 20
configurations in the aggregate summaries, covering only its 8M- and 27M-cell
input groups. Iteration counts were reduced for benchmarking practicality, although
production runs can reach millions of iterations.

  \begin{table}[!ht]
  \centering
  \caption{Problem configurations used in the single-GPU experiments. Each completed configuration was repeated five times on each evaluated GPU platform.}
  \label{tab:problem-configs}
  \begin{tabular}{@{}llcc@{}}
  \toprule
  \textbf{Application} & \textbf{Grid type} & \textbf{Configs} & \textbf{Iterations/run} \\
  \midrule
  CL3D     & 3D, $\sim$8M, 27M, 64M cells   & 30 & 220 \\
  TGV-SA   & 3D, $\sim$8M, 27M, 64M cells   & 30 & 300 \\
  TGV-SN   & 3D, $\sim$8M, 27M, 64M cells   & 30 & 500 \\
  TTI3D    & 3D, $\sim$8M, 27M, 64M cells   & 30 & 1001 \\
  SENGA2   & 3D, $\sim$17M cells       & 5  & 100 \\
  CL2D     & 2D, $\sim$8M, 27M, 64M cells   & 30 & 300 \\
  LBM2D    & 2D, $\sim$8M and 27M cells   & 20 & 400 \\
  LAPL2D   & 2D, $\sim$8M, 27M, 64M cells   & 30 & 400 \\
  \botrule
  \end{tabular}
  \end{table}

The multi-GPU (MPI decomposition) experiments were run on LUMI. Each node provides eight
MI250X GCDs, and each run uses one MPI process per GCD. The applications use the
HIP backend with GPU-aware MPI, so halo buffers are exchanged
directly from GPU memory. On 20 nodes (160 GCDs), CL3D, SENGA2, and TGV-SN are
run on a $1440^3$ grid of approximately 3.0 billion cells, and every
decomposition is executed once in each of the three OPS selection modes. In
addition, TGV-SN is run on 2, 3, 4, 8, 16, 20, 24, 32, and 40 nodes (16 to 320
GCDs), with the grid growing from $1008^3$ to $2720^3$ cells so that each GCD
holds approximately 64 million cells. For each node count, the default
decomposition is executed once with the default block shape and once with
precomputed replay, and up to three alternative decompositions are executed
once with precomputed replay. Table~\ref{tab:mpi-configs} lists the number of
decompositions analyzed in each study: the fastest ones from a preliminary
sweep over a representative set of process grids. On 20 nodes, where 63 grids
are possible, the sweep covered 33 for SENGA2 and 14 for CL3D; for TGV-SN, it
covered 12 of 15, 22 of 30, and 15 of 21 grids on 2, 3, and 4 nodes, and 7 to
12 grids on 8 to 40 nodes. For TGV-SN on the $1440^3$ grid there was no sweep,
and all five decompositions that were run are reported. On 20 nodes, some decompositions
are shared between applications, so the 20 application--decomposition cases
correspond to 11 different decompositions; with the 35 cases of the node-count
series, the 55 cases correspond to 42 different decompositions.

  \begin{table}[!ht]
  \centering
  \caption{Problem configurations used in the multi-GPU (MPI decomposition) experiments.}
  \label{tab:mpi-configs}
  \begin{tabular}{@{}lclcc@{}}
  \toprule
  \textbf{Application} & \textbf{Nodes} & \textbf{Grid type} & \textbf{Decomp.} & \textbf{Iterations/run} \\
  \midrule
  CL3D     & 20 & 3D, $1440^3$, $\sim$3.0B cells   & 9 & 2250 \\
  SENGA2   & 20 & 3D, $1440^3$, $\sim$3.0B cells   & 6 & 100 \\
  TGV-SN   & 20 & 3D, $1440^3$, $\sim$3.0B cells   & 5 & 500 \\
  TGV-SN   & 2--40 & 3D, $1008^3$--$2720^3$, $\sim$1.0B--20.1B cells & 35 & 500 \\
  \botrule
  \end{tabular}
  \end{table}

\FloatBarrier 
\section{Results}

Overall, the single-GPU experiments cover default OPS execution, dynamic autotuning with
online search, and precomputed replay across five GPU platforms. The aggregate
speedup analyses compare default OPS execution against
precomputed replay; with five repeats per application, input configuration, GPU, and analyzed mode, that dataset has 9,950 executions. Sections~\ref{sec:overview}--\ref{sec:input-shape} summarize speedup distributions, representative
wall-time comparisons, and input shape effects.
Section~\ref{sec:mpi-results} then evaluates the MPI decomposition on multiple
GPUs, which gives additional speedup on top of the tuned block shapes.

\subsection{Application-Level Speedup Overview}
\label{sec:overview}

\begin{figure}[!ht]
      \centering
      \includegraphics[width=1 \textwidth]{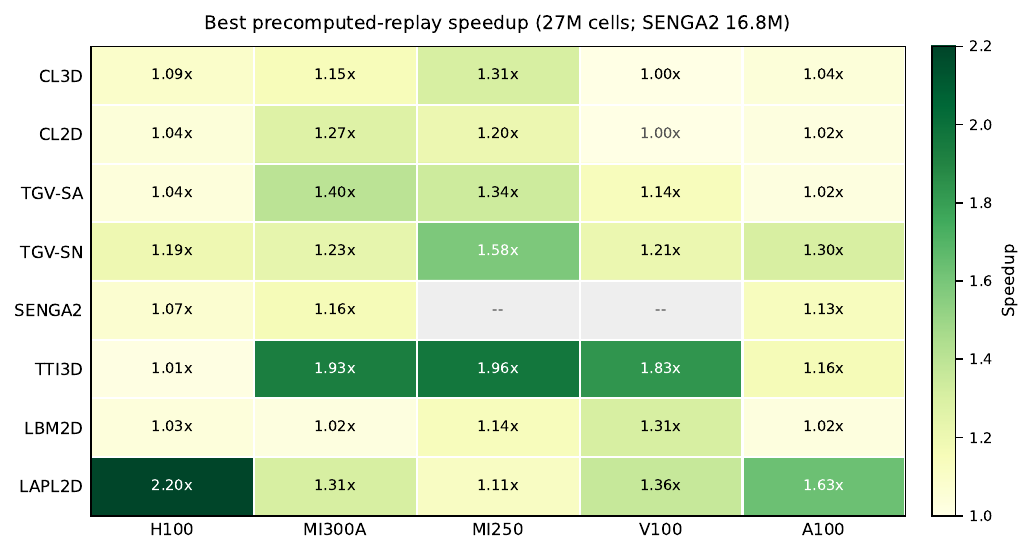}
      \caption{Best observed single-GPU precomputed-replay speedup over the default OPS launch
  configuration for each application/GPU pair at approximately 27 million cells,
  except SENGA2 at 16.8 million cells.}
      \label{fig:speedup-overview-app-gpu}

  \end{figure}

  As shown in Figure~\ref{fig:speedup-overview-app-gpu}, we preview
  application-level behavior by selecting, for each application and GPU, the
  input configuration with the highest observed precomputed-replay speedup among
  evaluated inputs with approximately 27 million cells, except SENGA2 at
  16.8 million cells. This is not a global
  summary; it shows where tuned per-kernel block shapes can improve performance
  across applications and GPU architectures. The complete distribution is
  analyzed in the following sections. The largest speedups are 2.20$\times$
  for LAPL2D on the H100 and 1.83--1.96$\times$ for TTI3D on the MI300A, MI250,
  and V100. In contrast, 13 of the 38 application/GPU pairs gain 10\% or less.

\subsection{Detailed Wall-Time and Speedup Results}

Table~\ref{tab:walltime-summary} reports median wall times for selected
representative GPU/application/input configurations.

\begin{table}[!ht]
  \centering
  \footnotesize\setlength{\tabcolsep}{3.5pt}
  \caption{Representative single-GPU wall-time summary and speedup ranges. Def. is default OPS execution, AT is dynamic
  autotuning, and Pre. is precomputed replay, for the listed input configuration; $S$ is Def./Pre.\ for that configuration. Min, Med., and Max summarize the speedup across all input-shape configurations with the listed number of cells.}
  \label{tab:walltime-summary}
  \begin{tabular}{@{}lllrrrrrrr@{}}
  \toprule
  \textbf{GPU} & \textbf{App} & \textbf{Grid (cells)} &
  \textbf{Def.} & \textbf{AT} & \textbf{Pre.} & \textbf{S} & \textbf{Min} & \textbf{Med.} & \textbf{Max} \\
  \midrule
  H100 & CL3D & $400{\times}300{\times}225$ (27.0M) & 7.60 & 12.52 & 7.15 & 1.063$\times$ & 1.051$\times$ & 1.069$\times$ & 1.090$\times$ \\
  H100 & TGV-SN & $450{\times}240{\times}250$ (27.0M) & 17.69 & 18.85 & 16.09 & 1.099$\times$ & 1.040$\times$ & 1.113$\times$ & 1.195$\times$ \\
  H100 & SENGA2 & $512{\times}512{\times}64$ (16.8M) & 144.31 & 150.54 & 139.93 & 1.031$\times$ & 1.028$\times$ & 1.032$\times$ & 1.073$\times$ \\
  H100 & TTI3D & $300{\times}300{\times}300$ (27.0M) & 1.31 & 1.93 & 1.31 & 1.003$\times$ & 0.999$\times$ & 1.000$\times$ & 1.010$\times$ \\
  H100 & LBM2D & $13500{\times}2000{\times}1$ (27.0M) & 12.71 & 12.68 & 12.32 & 1.032$\times$ & 1.029$\times$ & 1.030$\times$ & 1.032$\times$ \\
  H100 & LAPL2D & $9000{\times}3000{\times}1$ (27.0M) & 0.46 & 0.27 & 0.21 & 2.178$\times$ & 2.168$\times$ & 2.168$\times$ & 2.180$\times$ \\
  \midrule
  MI300A & CL3D & $450{\times}240{\times}250$ (27.0M) & 16.01 & 34.61 & 14.39 & 1.112$\times$ & 1.023$\times$ & 1.073$\times$ & 1.146$\times$ \\
  MI300A & TGV-SN & $450{\times}200{\times}300$ (27.0M) & 47.40 & 54.05 & 42.87 & 1.106$\times$ & 1.048$\times$ & 1.110$\times$ & 1.234$\times$ \\
  MI300A & SENGA2 & $1024{\times}256{\times}64$ (16.8M) & 184.33 & 499.81 & 159.28 & 1.157$\times$ & 1.099$\times$ & 1.146$\times$ & 1.159$\times$ \\
  MI300A & TTI3D & $450{\times}240{\times}250$ (27.0M) & 3.91 & 5.41 & 3.62 & 1.081$\times$ & 0.874$\times$ & 1.106$\times$ & 1.928$\times$ \\
  MI300A & LBM2D & $3000{\times}9000{\times}1$ (27.0M) & 18.87 & 19.04 & 18.75 & 1.006$\times$ & 1.006$\times$ & 1.007$\times$ & 1.009$\times$ \\
  MI300A & LAPL2D & $5196{\times}5196{\times}1$ (27.0M) & 0.55 & 0.49 & 0.44 & 1.247$\times$ & 1.256$\times$ & 1.262$\times$ & 1.307$\times$ \\
  \midrule
  MI250 & CL3D & $400{\times}300{\times}225$ (27.0M) & 25.59 & 56.18 & 24.74 & 1.034$\times$ & 1.027$\times$ & 1.079$\times$ & 1.307$\times$ \\
  MI250 & TGV-SN & $450{\times}250{\times}240$ (27.0M) & 90.62 & 88.56 & 67.33 & 1.346$\times$ & 1.285$\times$ & 1.333$\times$ & 1.583$\times$ \\
  MI250 & TTI3D & $450{\times}240{\times}250$ (27.0M) & 7.13 & 8.47 & 5.11 & 1.395$\times$ & 1.395$\times$ & 1.439$\times$ & 1.962$\times$ \\
  MI250 & LBM2D & $3000{\times}9000{\times}1$ (27.0M) & 23.41 & 22.84 & 21.32 & 1.098$\times$ & 1.098$\times$ & 1.122$\times$ & 1.139$\times$ \\
  MI250 & LAPL2D & $13500{\times}2000{\times}1$ (27.0M) & 0.97 & 0.94 & 0.87 & 1.113$\times$ & 1.104$\times$ & 1.109$\times$ & 1.113$\times$ \\
  \midrule
  V100 & CL3D & $450{\times}240{\times}250$ (27.0M) & 43.46 & 64.05 & 42.96 & 1.012$\times$ & 0.909$\times$ & 0.942$\times$ & 1.004$\times$ \\
  V100 & TGV-SN & $360{\times}300{\times}250$ (27.0M) & 102.63 & 98.77 & 87.00 & 1.180$\times$ & 1.157$\times$ & 1.176$\times$ & 1.209$\times$ \\
  V100 & TTI3D & $375{\times}300{\times}240$ (27.0M) & 9.77 & 7.55 & 5.37 & 1.818$\times$ & 1.705$\times$ & 1.793$\times$ & 1.834$\times$ \\
  V100 & LBM2D & $3000{\times}9000{\times}1$ (27.0M) & 64.49 & 57.32 & 50.84 & 1.268$\times$ & 1.269$\times$ & 1.278$\times$ & 1.299$\times$ \\
  V100 & LAPL2D & $9000{\times}3000{\times}1$ (27.0M) & 1.13 & 0.91 & 0.84 & 1.347$\times$ & 1.339$\times$ & 1.346$\times$ & 1.362$\times$ \\
  \midrule
  A100 & CL3D & $400{\times}300{\times}225$ (27.0M) & 16.81 & 22.83 & 16.35 & 1.028$\times$ & 1.024$\times$ & 1.035$\times$ & 1.042$\times$ \\
  A100 & TGV-SN & $450{\times}240{\times}250$ (27.0M) & 45.00 & 39.63 & 35.60 & 1.264$\times$ & 1.211$\times$ & 1.268$\times$ & 1.301$\times$ \\
  A100 & SENGA2 & $512{\times}512{\times}64$ (16.8M) & 273.30 & 272.32 & 262.71 & 1.040$\times$ & 1.027$\times$ & 1.039$\times$ & 1.134$\times$ \\
  A100 & TTI3D & $360{\times}300{\times}250$ (27.0M) & 2.44 & 3.63 & 2.40 & 1.017$\times$ & 0.966$\times$ & 1.014$\times$ & 1.155$\times$ \\
  A100 & LBM2D & $3000{\times}9000{\times}1$ (27.0M) & 21.09 & 21.13 & 20.75 & 1.017$\times$ & 1.016$\times$ & 1.017$\times$ & 1.019$\times$ \\
  A100 & LAPL2D & $2598{\times}10392{\times}1$ (27.0M) & 0.60 & 0.41 & 0.37 & 1.628$\times$ & 1.621$\times$ & 1.631$\times$ & 1.632$\times$ \\
  \botrule
  \end{tabular}
\end{table}

Dynamic autotuning runs are often slower than default OPS and precomputed replay
because it includes online exploration, which is not amortized by the reduced iteration
counts used for benchmarking (reduced in the interest of conserving compute time). Table~\ref{tab:walltime-summary} shows that
precomputed replay skips this search in representative runs, reaching
2.178$\times$ for LAPL2D on H100 and 1.818$\times$ for TTI3D on V100.
The LAPL2D runs take 0.21--1.13\,s.
The Min, Med., and Max columns show the corresponding ranges across input
shapes, with maxima of 2.180$\times$ for LAPL2D, 1.962$\times$ for TTI3D, and
1.583$\times$ for TGV-SN.

\subsection{Global Speedup Results}

For each application-grid-GPU case, we use the median speedup over its repeats.
Table~\ref{tab:speedup-distribution} groups the completed analyzed cases by GPU
and dimensionality; e.g., H100 3D aggregates the 3D application/input
configurations that pass the completion and memory filters on H100. V100 3D has
100 cases because SENGA2 is omitted on V100, CL3D contributes 20 analyzed
configurations, TGV-SA contributes 20, and TGV-SN and TTI3D contribute 30 each.

  \begin{table}[!ht]
  \centering
  \caption{Distribution of median single-GPU precomputed-replay speedups. Entries are counts of application-grid-GPU cases. Slow means $S<1$; no case has $S=1$ or lies on a bin boundary.}
  \label{tab:speedup-distribution}
  \begin{tabular}{@{}llrrrrr@{}}
  \toprule
  \textbf{GPU} & \textbf{Dim.} & \textbf{Cases} &
  \textbf{Slow} & \textbf{0--20\%} &
  \textbf{20--50\%} & \textbf{$\geq$50\%} \\
  \midrule
  H100   & 2D & 80  & 0  & 50  & 0  & 30 \\
  H100   & 3D & 125 & 4  & 113 & 8  & 0  \\
  MI300A & 2D & 80  & 10 & 34  & 36 & 0  \\
  MI300A & 3D & 125 & 5  & 64  & 35 & 21 \\
  MI250  & 2D & 80  & 0  & 79  & 1  & 0  \\
  MI250  & 3D & 120 & 1  & 43  & 60 & 16 \\
  V100   & 2D & 80  & 21 & 9   & 50 & 0  \\
  V100   & 3D & 100 & 20 & 47  & 13 & 20 \\
  A100   & 2D & 80  & 0  & 50  & 0  & 30 \\
  A100   & 3D & 125 & 11 & 88  & 26 & 0  \\
  \botrule
  \end{tabular}
  \end{table}

  Tuned per-kernel block shapes improve 923 of the 995 cases in
  Table~\ref{tab:speedup-distribution}; global median speedups are
  1.024$\times$ on A100, 1.036$\times$ on H100, 1.124$\times$ on MI250,
  1.178$\times$ on V100, and 1.183$\times$ on MI300A. H100, A100, and MI250 show no 2D regressions, MI300A and MI250X show stronger 3D gains, and V100 has the most
  regressions while still retaining many 20--50\% and above-50\% speedups.

\subsection{Impact of Input Shape on Runtime}
\label{sec:input-shape}

  Input problem shape can affect runtime even at a fixed cell count.
  Table~\ref{tab:grid-order-effect} compares precomputed-replay runs with the
  same total cell count but different input shapes. The reported ratio is the
  slower runtime divided by the faster runtime, not a speedup over default,
  non-autotuned OPS.

  \begin{table}[!ht]
  \centering
  \caption{Representative input shape effects in single-GPU precomputed replay. Fast and slow grids have the same total cell count with different input shapes. Times are medians over the repeats.}
  \label{tab:grid-order-effect}
  \setlength{\tabcolsep}{4pt}
  \begin{tabular}{@{}llccrrr@{}}
  \toprule
  \textbf{GPU} & \textbf{App} &
  \textbf{Fast grid} & \textbf{Slow grid} &
  \textbf{Fast (s)} & \textbf{Slow (s)} & \textbf{Ratio} \\
  \midrule
  H100   & CL3D  & $400{\times}160{\times}125$  & $250{\times}160{\times}200$  & 2.81  & 3.33  & 1.184 \\
  H100   & TGV-SN & $400{\times}300{\times}225$ & $450{\times}300{\times}200$ & 15.49 & 16.16 & 1.043 \\
  H100   & TGV-SA & $375{\times}300{\times}240$ & $450{\times}300{\times}200$ & 21.37 & 22.07 & 1.033 \\
  H100   & SENGA2 & $256{\times}256{\times}256$  & $1024{\times}512{\times}32$ & 128.35 & 166.97 & 1.301 \\
  MI300A & CL3D  & $640{\times}200{\times}500$  & $640{\times}400{\times}250$  & 28.79 & 32.55 & 1.131 \\
  MI300A & TGV-SN & $375{\times}240{\times}300$ & $450{\times}400{\times}150$ & 39.72 & 44.83 & 1.129 \\
  MI300A & TGV-SA & $375{\times}300{\times}240$ & $450{\times}200{\times}300$ & 41.52 & 44.55 & 1.073 \\
  MI300A & SENGA2 & $256{\times}256{\times}256$ & $1024{\times}512{\times}32$ & 141.18 & 190.08 & 1.346 \\
  MI250  & CL3D  & $375{\times}240{\times}300$  & $360{\times}300{\times}250$  & 22.77 & 29.24 & 1.284 \\
  V100   & LBM2D & $2263{\times}3536{\times}1$  & $3536{\times}2263{\times}1$  & 12.47 & 13.57 & 1.088 \\
  A100   & TTI3D & $640{\times}200{\times}500$  & $640{\times}500{\times}200$  & 5.52  & 6.04  & 1.094 \\
  A100   & TGV-SN & $400{\times}300{\times}225$ & $375{\times}300{\times}240$ & 34.22 & 35.83 & 1.047 \\
  A100   & TGV-SA & $450{\times}400{\times}150$ & $300{\times}300{\times}300$ & 48.66 & 49.04 & 1.008 \\
  A100   & SENGA2 & $256{\times}256{\times}256$ & $1024{\times}512{\times}32$ & 246.46 & 293.10 & 1.189 \\
  \botrule
  \end{tabular}
  \end{table}

  Changing only the input shape while preserving the same total cell
  count can change precomputed-replay runtime by 0.8--34.6\% in these
  representative cases. The largest listed effect occurs for SENGA2 on MI300A,
  while SENGA2 also shows 30.1\% on H100 and 18.9\% on A100. Over all 101
  groups of inputs that share the application, the GPU, and the cell count (ten
  shapes per group, five for SENGA2), the slowest shape is a median of 4.7\%
  slower than the fastest one in precomputed replay, more than 10\% slower in 26
  groups, and at most 47.2\% slower (TTI3D on MI300A at 27 million cells). With
  the default block shape the corresponding values are 5.4\%, 34 groups, and
  71.7\%, so the sensitivity belongs to the application and its geometry and is
  not introduced by the tuning. These
  slowdowns come with a change of input shape alone: the cell count is the same
  in each pair and both runs use tuned block shapes. The shape changes several
  things at once: the length of the contiguous runs along $x$, the share of
  boundary and halo points, and the number of partially filled blocks at the edge
  of the range; Table~\ref{tab:grid-order-effect} does not separate them.
  Problem size alone therefore
  does not determine performance: the shape of the local domain also matters,
  which is what an MPI decomposition changes in the multi-GPU case.

  \subsection{MPI Decomposition with Tuned Block Shapes}
  \label{sec:mpi-results}

\begin{figure}[!ht]
      \centering
      \includegraphics[width=1\textwidth]{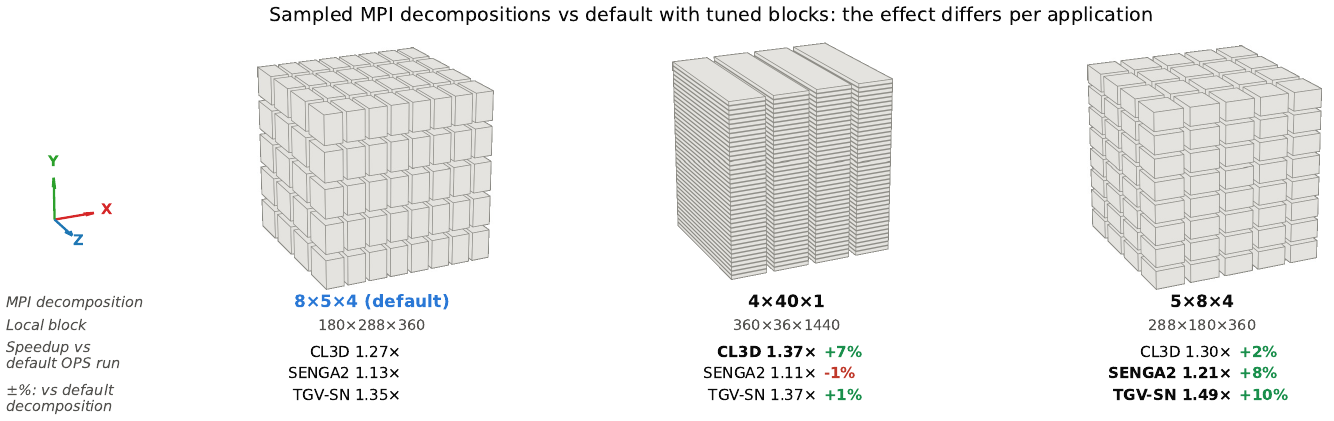}
       \caption{Speedup over the default OPS run (default MPI decomposition,
  default block shape) for the default decomposition and two sampled
  alternatives, all three with tuned block shapes (precomputed replay), at
  $1440^3$ cells on 20 nodes (160 GCDs). The speedups of the default
  decomposition are therefore due to block-shape tuning alone; percentages are
  changes relative to it. ``Local block'' is the sub-domain of one process.}
      \label{fig:speedup-mpi-decomposition}
  \end{figure}

  We therefore evaluate the MPI decomposition, which sets the local sub-domain
  shape of every GPU, with tuned block shapes.
  Figure~\ref{fig:speedup-mpi-decomposition} shows the default
  decomposition and two sampled alternatives; it is not a global result.

  Figure~\ref{fig:speedup-mpi-decomposition} also shows that a given
  decomposition is not the best choice for every application, the same
  principle observed for the block shape. $4{\times}40{\times}1$ is the fastest
  of the three for CL3D (7\% faster than the default decomposition with tuned
  block shapes) but changes SENGA2 by only 1\%, while $5{\times}8{\times}4$ is the fastest for SENGA2 and TGV-SN (8\% and 10\% faster) and changes CL3D by only 2\%.

\begin{figure}[!ht]
  \centering
  \includegraphics[width=\textwidth]{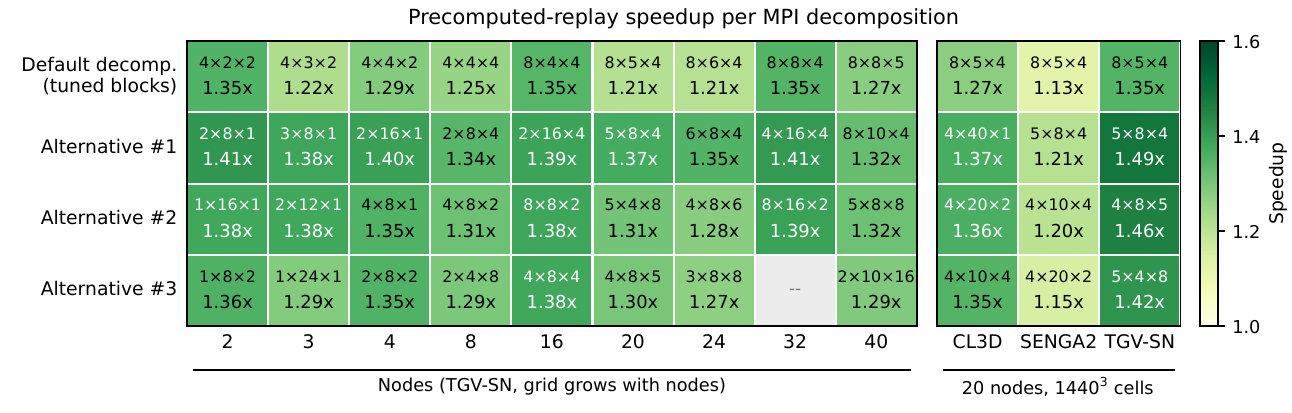}
  \caption{Speedup over the default OPS run for the default MPI decomposition
  and the three fastest alternatives, with tuned block shapes: TGV-SN on 2--40
  nodes (left), three applications on 20 nodes (right).}
  \label{fig:speedup-mpi-nodes}
\end{figure}

  Figure~\ref{fig:speedup-mpi-nodes} shows that, beyond block-shape
  autotuning, changing the MPI decomposition still reduces the wall-clock
  time: the fastest alternative is 3--13\% faster than the default
  decomposition with tuned block shapes for TGV-SN on 2 to 40 nodes, and 7--10\%
  faster for the three applications at $1440^3$ cells on 20 nodes.

Table~\ref{tab:mpi-walltime-summary} reports the wall times of the default
decomposition and the three fastest alternatives of each application on 20
nodes.

  \begin{table}[!ht]
  \renewcommand{\arraystretch}{0.78}
  \centering
  \caption{Wall-time summary of the MPI decomposition study on 20 nodes
  (160 GCDs, $1440^3$ cells). For each application we show the default
  decomposition and the three fastest alternatives. Def. is default OPS
  execution, AT is dynamic autotuning, and Pre. is precomputed replay, in
  seconds. $S$ is Def./Pre.\ on the same decomposition; $S_{\mathrm{MPI}}$ and $S_{\mathrm{total}}$ are defined in Section~\ref{sec:methodology}.}
  \label{tab:mpi-walltime-summary}
  \begin{tabular}{@{}llrrrrrr@{}}
  \toprule
  \textbf{App} & \textbf{Decomp.} & \textbf{Def.} & \textbf{AT} & \textbf{Pre.} &
  \textbf{$S$} & \textbf{$S_{\mathrm{MPI}}$} & \textbf{$S_{\mathrm{total}}$} \\
  \midrule
  CL3D   & $8{\times}5{\times}4$ (default) & 295.86 & 308.38 & 232.20 & 1.274$\times$ & 1.000$\times$ & 1.274$\times$ \\
  CL3D   & $4{\times}40{\times}1$ & 275.80 & 283.42 & 216.33 & 1.275$\times$ & 1.073$\times$ & 1.368$\times$ \\
  CL3D   & $4{\times}20{\times}2$ & 273.98 & 283.98 & 217.38 & 1.260$\times$ & 1.068$\times$ & 1.361$\times$ \\
  CL3D   & $4{\times}10{\times}4$ & 279.59 & 291.63 & 219.13 & 1.276$\times$ & 1.060$\times$ & 1.350$\times$ \\
  \midrule
  SENGA2 & $8{\times}5{\times}4$ (default) & 445.87 & 463.94 & 395.95 & 1.126$\times$ & 1.000$\times$ & 1.126$\times$ \\
  SENGA2 & $5{\times}8{\times}4$ & 397.07 & 423.91 & 367.91 & 1.079$\times$ & 1.076$\times$ & 1.212$\times$ \\
  SENGA2 & $4{\times}10{\times}4$ & 423.82 & 451.79 & 370.16 & 1.145$\times$ & 1.070$\times$ & 1.205$\times$ \\
  SENGA2 & $4{\times}20{\times}2$ & 439.90 & 462.59 & 386.51 & 1.138$\times$ & 1.024$\times$ & 1.154$\times$ \\
  \midrule
  TGV-SN & $8{\times}5{\times}4$ (default) & 77.69 & 85.27 & 57.57 & 1.350$\times$ & 1.000$\times$ & 1.350$\times$ \\
  TGV-SN & $5{\times}8{\times}4$ & 63.33 & 73.62 & 52.26 & 1.212$\times$ & 1.102$\times$ & 1.487$\times$ \\
  TGV-SN & $4{\times}8{\times}5$ & 73.53 & 85.11 & 53.17 & 1.383$\times$ & 1.083$\times$ & 1.461$\times$ \\
  TGV-SN & $5{\times}4{\times}8$ & 66.16 & 78.78 & 54.76 & 1.208$\times$ & 1.051$\times$ & 1.419$\times$ \\
  \botrule
  \end{tabular}
  \end{table}
  Block-shape tuning and MPI decomposition behave differently. On a single
  GPU, tuned block shapes improve most cases
  (Table~\ref{tab:speedup-distribution}), with speedups of 50\% or more in
  117 of the 995 cases, but 72 cases are slower than the default. In the MPI decomposition study, no case is slower than the default OPS run ($S_{\mathrm{total}}>1$ in all 20 cases), but no case reaches 50\% either: 16 of the 20
  cases fall between 20\% and 50\% (all 9 for CL3D, all 5 for TGV-SN, and 2 of
  the 6 for SENGA2), and the lowest speedup is above 10\%
  (1.113$\times$, Table~\ref{tab:mpi-aggregate-speedups}). The gain from block-shape tuning also depends on the decomposition: between the default decomposition and $5{\times}8{\times}4$, $S$ changes from 1.350$\times$ to 1.212$\times$ for TGV-SN and from 1.126$\times$ to 1.079$\times$ for SENGA2, while it stays between 1.26$\times$ and 1.28$\times$ for the CL3D decompositions of Table~\ref{tab:mpi-walltime-summary}.

\begin{table}[!ht]
  \centering
  \caption{Precomputed-replay speedup ranges across MPI decompositions on 20
  nodes (160 GCDs). For each application, Min, Median, and Max summarize $S_{\mathrm{total}}$ (Section~\ref{sec:methodology}) across the listed number of decompositions. The SENGA2 and TGV-SN counts include
  $4{\times}40{\times}1$, measured in separate campaigns and scaled by the
  ratio to the default decomposition measured in the same campaign.}
  \label{tab:mpi-aggregate-speedups}
  \begin{tabular}{@{}lllrrrr@{}}
  \toprule
  \textbf{GPUs} & \textbf{App} & \textbf{Cells} &
  \textbf{Decomps} & \textbf{Min} & \textbf{Median} & \textbf{Max} \\
  \midrule
  160$\times$MI250 & CL3D   & $1440^3$ (3.0B) & 9 & 1.274$\times$ & 1.328$\times$ & 1.368$\times$ \\
  160$\times$MI250 & SENGA2 & $1440^3$ (3.0B) & 6 & 1.113$\times$ & 1.143$\times$ & 1.212$\times$ \\
  160$\times$MI250 & TGV-SN & $1440^3$ (3.0B) & 5 & 1.350$\times$ & 1.419$\times$ & 1.487$\times$ \\
  \botrule
  \end{tabular}
  \end{table}

\begin{figure}[!ht]
    \centering
    \includegraphics[width=0.8\textwidth]{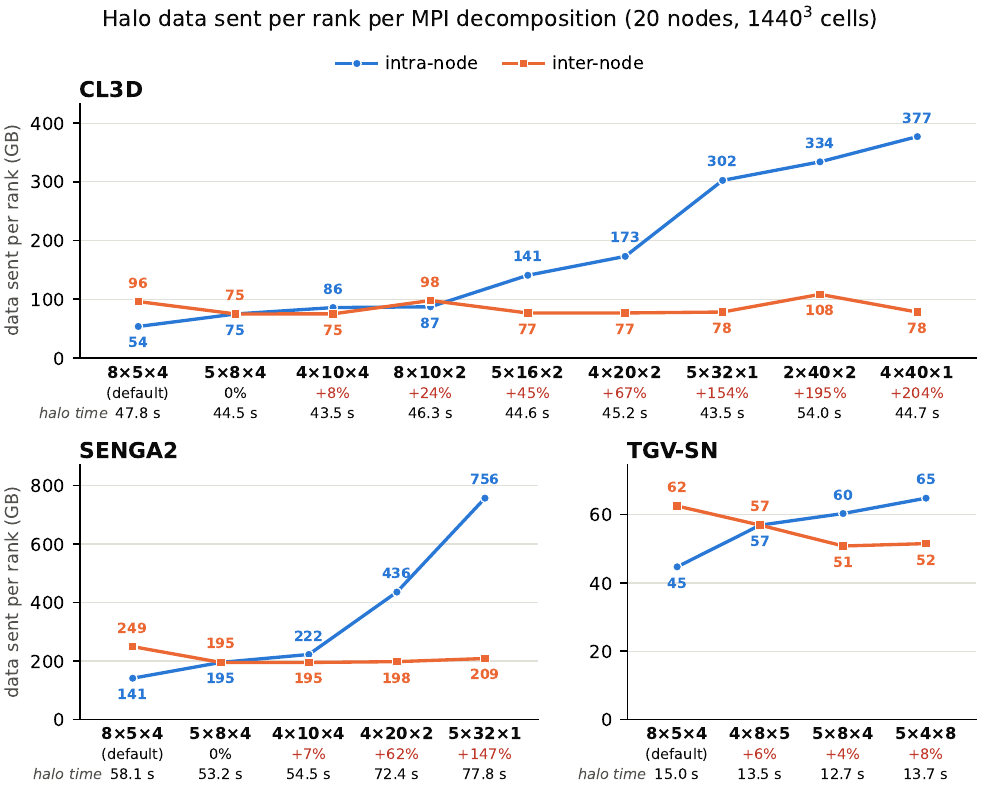}
    \caption{Halo volume per rank, split into intra-node and inter-node traffic
  with Algorithm~\ref{alg:intra-inter-split}, for the MPI decompositions of the
  20-node study ($1440^3$ cells, 160 GCDs, precomputed replay). Decompositions are
  sorted by intra-node volume. Percentages give the change of the total halo volume
  relative to the default decomposition $8{\times}5{\times}4$, and the last line
  gives the halo-exchange time of each run (Figure~\ref{fig:halo-intra-inter-all}). $4{\times}40{\times}1$ is not shown for SENGA2 and TGV-SN.}
    \label{fig:halo-volume-intra-inter}
\end{figure}

\begin{figure}[!ht]
    \centering
    \includegraphics[width=\textwidth]{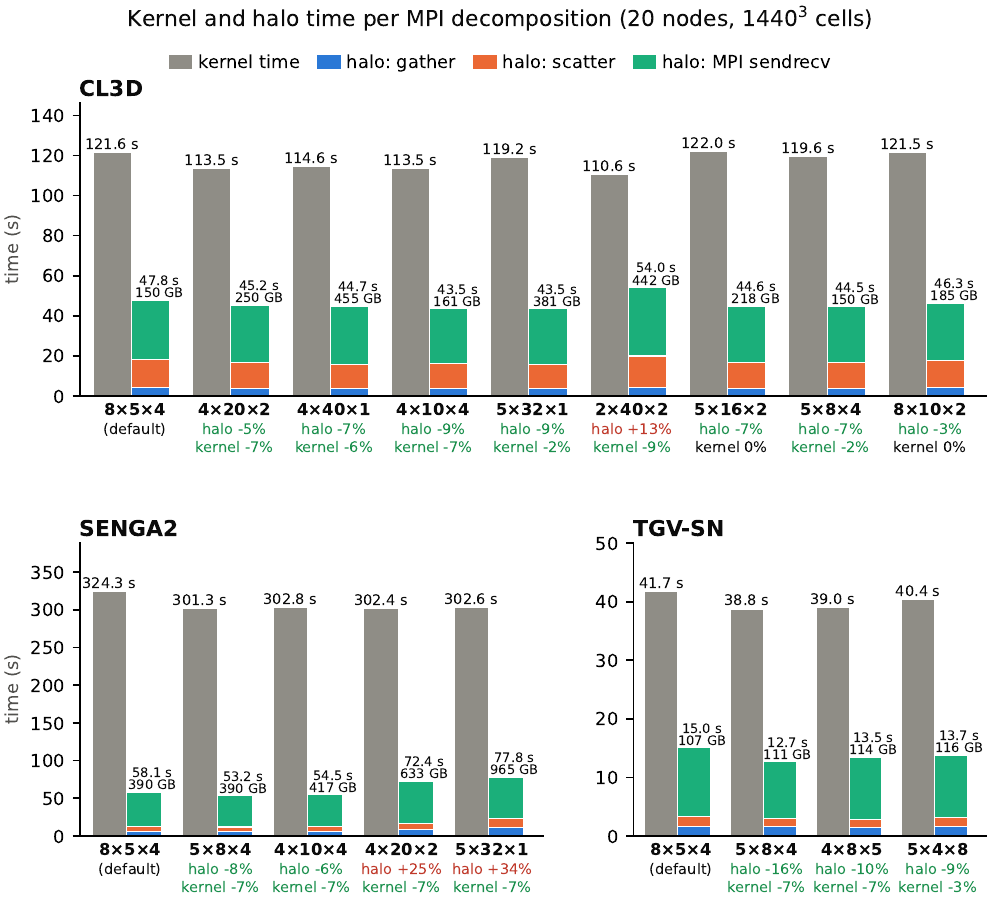}
    \caption{Kernel time and halo-exchange time of the MPI decompositions of the
  20-node study in precomputed replay mode ($1440^3$ cells, 160 GCDs). For each
  decomposition, the gray bar is the kernel time, printed above it, and the stacked bar splits the
  halo time per rank into gather, scatter, and MPI sendrecv; the label above it
  gives the halo time and the data sent per rank. Percentages are changes relative
  to the default decomposition $8{\times}5{\times}4$.}
    \label{fig:halo-intra-inter-all}
\end{figure}

Figure~\ref{fig:halo-volume-intra-inter} splits the halo volume of each run of the 20-node study into intra-node and inter-node traffic (Section~\ref{sec:halo-instrumentation}), and Figure~\ref{fig:halo-intra-inter-all} separates the run into kernel time and halo-exchange time. With the fastest decomposition, the kernel time falls more than the halo time in the three applications: for SENGA2 with $5{\times}8{\times}4$, by 23.0\,s (324.3 to 301.3\,s) against 4.9\,s; for CL3D with $4{\times}40{\times}1$, by 7.0\,s against 3.1\,s; and for TGV-SN with $5{\times}8{\times}4$, by 2.9\,s against 2.3\,s. The kernel time accounts for 82\% of the wall-time gain for SENGA2, 55\% for TGV-SN, and 44\% for CL3D, where 5.8 of the 15.9\,s gained are outside both timers. The decomposition therefore acts through the local sub-domain shape on which the kernels run, as the input shape does on a single GPU (Section~\ref{sec:input-shape}), and not only through the halo exchange.

The kernel time of each run is printed above its gray bar in
Figure~\ref{fig:halo-intra-inter-all}. Grouped by the number of processes along
$x$, $P_x$ (the first factor of each decomposition), which sets the local extent
in $x$ ($1440/P_x$ points), the CL3D kernel times are 121.6 and 121.5\,s with
$P_x=8$ (180 points), 119.2, 122.0, and 119.6\,s with $P_x=5$ (288), 113.5,
114.6, and 113.5\,s with $P_x=4$ (360), and 110.6\,s with $P_x=2$ (720), largely
independent of how $y$ and $z$ are divided. For SENGA2, the four alternatives
($P_x=4$ or $5$) take 301.3--302.8\,s against 324.3\,s for the default
decomposition ($P_x=8$). TGV-SN shows the same direction less regularly (38.8--40.4\,s against 41.7\,s). The default decomposition places the most cuts along $x$, the
unit-stride index of the OPS data layout. These runs do not isolate the cause: the
extents in $y$ and $z$ and the selected block shapes change at the same time.

The halo exchange behaves differently. The halo volume grows with the area of
the cuts, so the flattest decompositions send up to three times more data per
rank than the default one (455 against 150\,GB for CL3D with
$4{\times}40{\times}1$), yet their halo time is not higher (44.7 against
47.8\,s). Figure~\ref{fig:halo-volume-intra-inter} shows that this growth is
intra-node traffic (54 to 377\,GB), while the inter-node traffic falls (96 to
78\,GB). Across the nine CL3D decompositions the halo time follows the
inter-node volume and not the total: 43.5--45.2\,s for 75--78\,GB,
46.3--47.8\,s for 96--98\,GB, and 54.0\,s for 108\,GB, while the intra-node
volume varies by a factor of seven. This is consistent with intra-node
transfers being cheaper than inter-node ones.

Intra-node traffic is not free, however. For SENGA2 the inter-node volume of
the four alternatives is nearly constant (195--209\,GB), but the halo time
rises from 53.2\,s to 72.4 and 77.8\,s as the intra-node volume grows from 195
to 436 and 756\,GB: $4{\times}20{\times}2$ and $5{\times}32{\times}1$ spend
25\% and 34\% more time in the halo exchange than the default decomposition
and lose part of their kernel-time gain. In the three applications, the fastest
decomposition combines a lower kernel time with a lower inter-node volume than
the default one. Two limits apply to this analysis: the timers do not separate
intra-node from inter-node transfer time, so the role of each is inferred from
the volumes, and each decomposition was run once, so differences of 1--2\%
should not be interpreted.
Because the reported decompositions were preselected (Section~\ref{sec:setup}), they do not show how much a poor decomposition can cost. All measurements come from one system, LUMI, with eight GCDs per node and a
single MPI implementation; on a system with a different number of GPUs per node or a
different MPI library, the same decomposition gives a different intra-node and
inter-node split, and the ranking of decompositions may change.

\FloatBarrier 
\section{Conclusions and Future Work}

We have shown that GPU block shape has a significant impact on
structured-mesh application performance, and that the best choice depends on the
kernel, input shape, and GPU architecture. The replay experiments isolate
the benefit of tuned block shapes from online-search overhead,
demonstrating that launch-configuration tuning can improve OPS application
performance below the user-code level.

The results also show that performance sensitivity is not limited to the selected
block shape. At fixed cell count, changing the input shape can produce
measurable runtime dispersion, and this sensitivity varies across applications
and GPUs. This motivates tuning the MPI decomposition, which determines the
local sub-domain shape that each GPU computes.

Following this motivation, the multi-GPU study shows that the MPI decomposition
gives additional performance beyond the tuned block shapes. With tuned block shapes,
the fastest alternative decomposition is 3--13\% faster than the default
decomposition for TGV-SN on 2 to 40 nodes, and 7--10\% faster for the three
applications on 20 nodes, and no single decomposition is the best for every
application. In the three applications the kernel time, which depends on the local sub-domain shape, falls more than the halo time: in these runs, the decompositions with fewer cuts along $x$
have the lower kernel times. The halo measurements characterize the communication side: the halo volume
grows with the area of the cuts between sub-domains, up to about three times
for the flattest decompositions, but the growth is almost entirely intra-node
traffic (Figure~\ref{fig:halo-volume-intra-inter}). In the three applications,
the fastest decomposition sends less data between nodes than the default one.

Future work builds on these two results. Having shown why autotuning matters
through the effects of the tuned block shape and of the MPI decomposition, we
can use the records produced by the tuning runs to train machine-learning models:
the best shape of each kernel and its timing, the kernel metadata, the local
sub-domain shape, the decomposition, and the intra-node and inter-node halo
volumes. The goal is to predict, for an application in production, a
near-optimal block shape for each kernel, as Cui and
Feng~\cite{cui2021iterml} do for GPU thread-block dimensions, and also an MPI
decomposition, which their work does not address, without an exhaustive search.

\backmatter

\bmhead{Acknowledgements}

This research was supported by the National Research, Development and
Innovation Fund of Hungary (FK 145931), under the FK 23 funding scheme.
We acknowledge Digital Government Development and Project Management Ltd.
for awarding us access to the Komondor HPC facility in Hungary.
We acknowledge the EuroHPC Joint Undertaking for awarding this project access
to the EuroHPC supercomputer LUMI, hosted by CSC (Finland) and the LUMI
consortium through a EuroHPC Regular Access call.
An AI tool (Gemini) was used to draft an initial version of
Figure~\ref{fig:ops-workflow-tuning}; the final figure was redrawn and
verified by the authors.


\bibliography{sn-bibliography}

\end{document}